\documentclass[trackchanges]{aastex701}

\usepackage{amsmath}
\usepackage{subcaption}

\usepackage{blindtext}
\nolinenumbers

\begin{document}




\title{CMB Secondary Measurements Rule Out Modified Cosmology for High-Redshift JWST Observations}

\author[orcid=0009-0007-4664-4820]{Harsh Mehta}
\email[show]{harsh.mehta@tifr.res.in}  
\affiliation{Department of Astronomy and Astrophysics, Tata Institute of Fundamental Research, Homi Bhabha Road, Mumbai, 400005, India}

\author[orcid=0000-0002-3373-5236]{Suvodip Mukherjee} 
\email[show]{suvodip@tifr.res.in}

\affiliation{Department of Astronomy and Astrophysics, Tata Institute of Fundamental Research, Homi Bhabha Road, Mumbai, 400005, India}



\begin{abstract}
The enhanced abundance of high-redshift galaxies reported by the James Webb Space Telescope (JWST) has raised questions about whether these observations point to a modified cosmological power spectrum at small scales or can be explained by changes in galaxy formation. In this work, we investigate how small-scale CMB observations from the Atacama Cosmology Telescope (ACT) can help distinguish these possibilities by using CMB weak lensing and the small-scale patchy kinematic Sunyaev-Zel'dovich (kSZ) signal during reionization, which captures respectively the effect of enhanced small-scale dark matter structure and the small-scale ionized hydrogen fraction in the intergalactic medium which traces the UV luminosity from galaxies. We perform the first joint analysis combining CMB weak lensing and patchy-kSZ measurements to investigate the consistency of the enhanced galaxy abundance, as seen by JWST at high redshifts, by a modified cosmological matter power spectrum at small-scale marginalizing over various foregrounds. This joint analysis yields 95\% credible upper limits on the small-scale cosmological modification parameter ($b_{\delta z}$) $<0.18$ for the optical depth obtained using Planck data, which weakens to $b_{\delta z}<0.34$ for the WMAP best-fit optical depth measurement. Both these constraints confidently rule out for the first time using CMB data the possibility of a modified small-scale cosmological matter power spectrum as the sole explanation for high-redshift JWST observations. 
\end{abstract}


\section{Introduction}
\label{sec:intro}
The Lambda Cold Dark Matter ($\Lambda$CDM) paradigm successfully describes the Universe on large scales, accounting for observations of the cosmic microwave background (CMB), the formation of large-scale structure (LSS), and cosmic expansion. However, observations with the James Webb Space Telescope (JWST) have identified unexpectedly luminous and massive galaxy candidates at very high redshifts, including systems at $z>10$ and approaching $z\sim14$ \citep{labbe2023population,harikane2025jwst}. These observations raise questions about whether standard expectations for early galaxy formation within $\Lambda$CDM can adequately explain the abundance and properties of these systems.

In the standard hierarchical structure formation scenario, smaller dark matter halos progressively merge to form increasingly massive structures \citep{press1974formation}
. The abundance of massive halos at $z>10$ is therefore expected to be limited, making the rapid assembly of the stellar masses inferred from JWST challenging. Possible explanations include enhanced star formation efficiency, modifications to galaxy formation physics, or departures from the standard cosmological model \citep{garcia2017primordial,lovell2023extreme,fakhry2025high,Yavari:2026qgq}. While changes to the underlying matter fluctuations affect the abundance of dark matter halos, modifications to stellar and galactic physics primarily influence their star formation efficiencies, ultraviolet (UV) luminosities, and ionizing photon production. Distinguishing these possibilities requires complementary probes of both the matter distribution and the astrophysics of galaxy formation such as CMB weak lensing and kinematic Sunyaev-Zel'dovich (kSZ) signal, as shown by \citet{Mehta:2025xwf}.
The UV emission from high-redshift galaxies can be probed through Thomson scattering by free electrons, which modifies the primary CMB and generates secondary anisotropies, including the kinematic Sunyaev–Zel'dovich (kSZ) effect \citep{mcquinn2005kinetic,chen2023patchy}. The kSZ signal receives contributions from both the fully ionized post-reionization Universe and the inhomogeneous ionization field during reionization. While the post-reionization contribution is constrained to \(D_{\ell}=1.65\,\mu{\rm K}^2\) at \(\ell=3000\) \citep{shaw2012deconstructing}, the patchy-kSZ signal probes the onset and duration of reionization and its dependence on the galaxy mass function \citep{park2013kinetic,paul2021inevitable,chen2023patchy,jain2024probing}, providing an independent probe of early galaxy populations. An enhancement in small-scale matter fluctuations could increase the abundance of massive high-redshift halos, facilitating earlier galaxy formation and reionization \citep{endsley2023jwst}. This would also affect CMB lensing, which probes the integrated gravitational potentials along the line of sight \citep{Hu:2000ee}, as well as the kSZ signal through changes in the matter and velocity fields. Thus, combining CMB lensing and patchy-kSZ measurements can help distinguish modifications to the cosmological matter distribution from changes in early galaxy astrophysics \citep{Mehta:2025xwf}.

The high angular resolution and sensitivity of the Atacama Cosmology Telescope (ACT) \citep{Fowler2010}, and South Pole Telescope (SPT) \citep{Carlstrom2011}, together with future observations from the Simons Observatory (SO) \citep{Ade_2019}, allow measurements of small-scale CMB fluctuations. In particular, CMB lensing measurements extending to \(L\sim2000\) probe matter fluctuations at \(k>0.1\,{\rm Mpc}^{-1}\) and \(z>6\), overlapping the scales relevant to the formation of JWST-observed early galaxies.

\begin{figure}
\centering
\includegraphics[height=7cm,width=10cm]{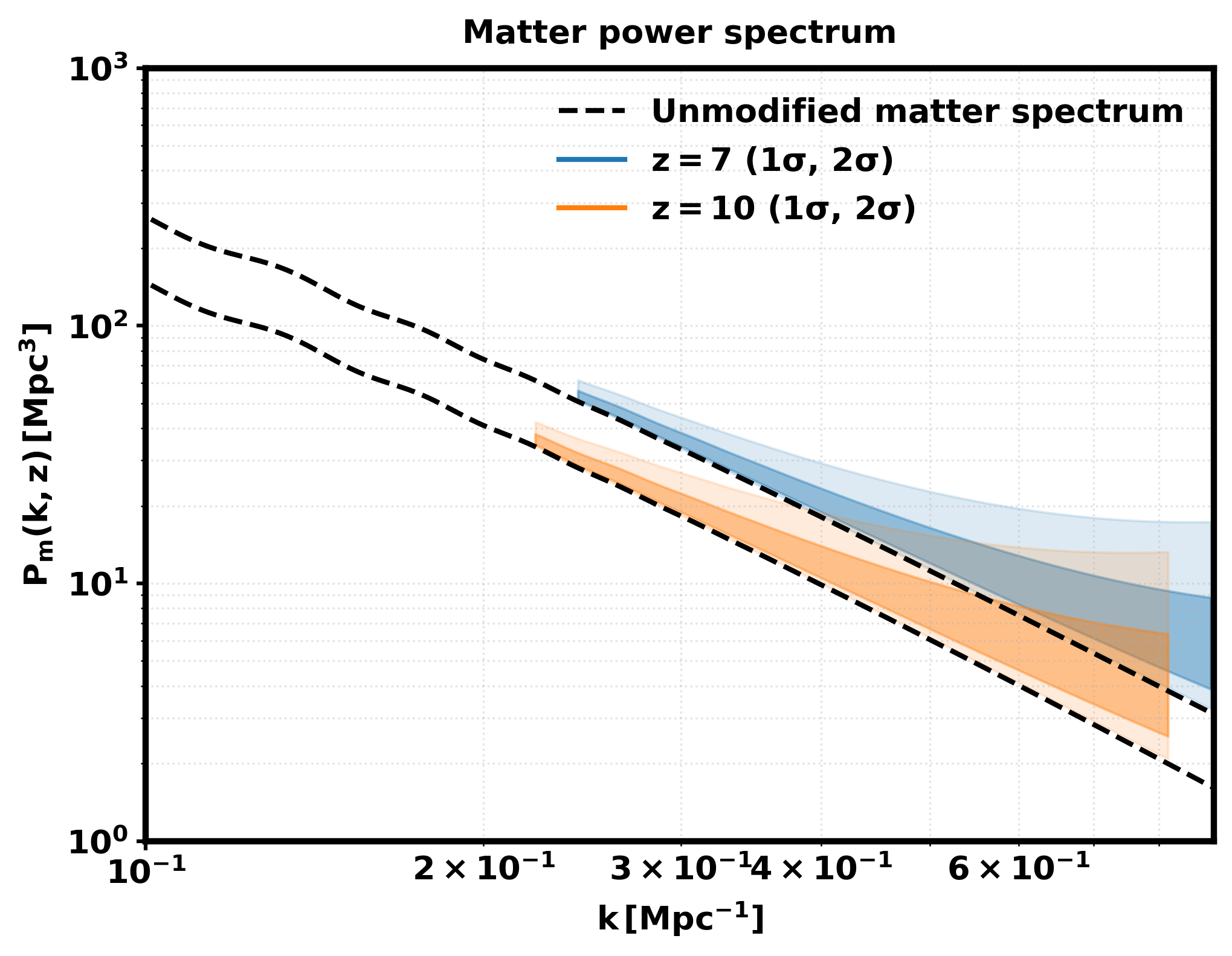}
\caption{Constraints on the matter power spectrum from the joint CMB lensing and patchy-kSZ analysis at $z=7$ and $10$. The fiducial $\Lambda$CDM spectra are shown as dashed lines, while the thicker and lighter shaded regions denote the $68\%$ and $95\%$ confidence interval (C.I.), respectively.}
\label{fig:matpow}
\end{figure}

In this work, we perform the first joint CMB lensing--patchy-kSZ analysis to explore the possibility of modified cosmological power spectrum to explain the JWST observations at high redshifts using ACT data. Throughout this work, we adopt natural units, $\hbar=c=k_B=1$, and the Planck 2018 cosmological parameters \citep{aghanim2020planck}. The main result of the paper is shown in Fig.~\ref{fig:matpow} which depicts the inferred matter power spectrum at $z=7$ and 10, with shaded regions representing the $1\sigma$ and $2\sigma$ constraints and dashed curves indicating the fiducial $\Lambda$CDM predictions. Since the matter power spectrum determines the abundance of dark matter halos and the initial conditions for galaxy formation, these constraints provide a complementary means of testing whether enhanced small-scale structure could explain the JWST observations. The minimum and maximum wavenumbers are sensitive to the ACT multipole range accessible from observations (using Limber relation, $k\chi(z)\approx\ell$), with multipole range in our analysis being $2175 < \ell < 7525$. Future higher-resolution CMB surveys will extend these constraints to even smaller physical scales. This constraints rules out the possibility of modified cosmological power spectrum as the only avenue to explain JWST observations \citep{Mehta:2025xwf}. 


\section{Probing Cosmology and Astrophysics using Joint Analysis of CMB Lensing and Patchy-kSZ}
Motivated by the enhanced abundance of high-redshift galaxies observed by JWST, which may indicate additional small-scale matter power beyond the $\Lambda$CDM prediction \citep{labbe2023population,harikane2025jwst}, we adopt a phenomenological generalized bias parametrization of scale- and redshift-dependent modification to the matter distribution. Such enhancements can arise from diverse physical scenarios, including axion dark matter, primordial black holes, and features in the inflationary potential \citep{garcia2017primordial,fakhry2025high,Yavari:2026qgq}. Rather than assuming a specific mechanism, this parametrization allows us to investigate the impact of additional small-scale power on CMB lensing and kSZ observables in a model-independent manner. We phenomenologically describe departures from the standard matter power spectrum through a scale- and redshift-dependent modification (see \citet{Mehta:2025xwf} for further details on the generalized bias form),
\begin{equation}
b_{\delta}^2(k,z)=b_{\delta 0}+b_{\delta z}\left(\frac{z}{z_0}\right)\left(\frac{k}{k_0}\right)^2,
\end{equation}
where the quadratic dependence on $k$ represents the leading scale-dependent correction beyond a scale-independent term, consistent with an analytic expansion of isotropic modifications in the wavevector components \citep{Carrasco:2012cv}. The modified matter power spectrum is then given by
\begin{equation}
P_{\delta\delta}(k,z)=b_{\delta}^2(k,z)\bar{P}_{\delta\delta}(k,z),
\end{equation}
where $\bar{P}_{\delta\delta}$ is the fiducial $\Lambda$CDM matter power spectrum, and $k_0$ and $z_0$ are the normalization wavenumber and redshift, respectively. We adopt $k_0 = 0.1 \, \rm{Mpc}^{-1}$ and $z_0 = 100$. This modification changes the gravitational potentials sourced by matter fluctuations and consequently affects the CMB lensing potential power spectrum, $C_L^{\psi}$, which is an integrated probe of the matter distribution along the line of sight.  In particular, enhanced small-scale power at high redshifts produces a larger contribution to lensing at high multipoles, with the Limber correspondence $k\chi\simeq L+1/2$ connecting angular and physical scales. 
The angular power spectrum of the lensing potential can be written as \citep{Mehta:2025xwf},
\begin{equation}
C_{\ell}^{\psi}
=
\frac{9\Omega_m^2(z)H^4(z)\ell^2(\ell+1)^2}{4\pi^3}
\int_{0}^{\chi_*}
\chi d\chi
\frac{P_{\delta\delta}}{k_{\ell}}
\left(\frac{k_{\ell}}{\chi},z(\chi)\right)
\left(
\frac{\chi_*-\chi}{\chi\chi_*}
\right)^2 ,
\label{equ:clpsi}
\end{equation}
where the Limber relation gives
$k_{\ell}=(\ell+1/2)/\chi$. Here, $\chi_*$ denotes the comoving distance to the surface of last scattering, corresponding to $z\simeq1089$. The quantities $\Omega_m(z)$ and $H(z)$ denote the matter density parameter and Hubble parameter at redshift $z$, respectively, and $P_{\delta\delta}$ represents the matter power spectrum. 

The same modification also affects the patchy-kSZ signal through changes in the peculiar velocities and the abundance and distribution of ionizing sources. In addition, the electron distribution depends on astrophysical processes governing ionizing photon production and escape during reionization. We capture this dependence through an effective electron-density bias,
\begin{equation}
b_e^2(k,z)=\left[b_{e0}+b_{ez}\left(\frac{z}{z_0}\right)
\left(\frac{k}{k_0}\right)^2\right]\times10^{-7},
\end{equation}
where $b_{e0}$ and $b_{ez}$ describe its baseline and scale- and redshift-dependent contributions, respectively and we employ the normalizations $k_0 = 0.1 \, \rm{Mpc}^{-1}$ and $z_0 = 100$. The transverse electron-momentum power spectrum is then parametrized as
\begin{equation}
P_{q_\perp}(k,z)=b_{\delta}^2(k,z)b_e^2(k,z)
P_{\delta\delta}(k,z).
\end{equation}

The kSZ power spectrum can then   be expressed as \citep{Mehta:2025xwf},
\begin{equation}
C_{\ell}^{\rm{kSZ}}
=
(\sigma_T\bar{n}_{e0}T_0)^2
\int d\chi
\frac{\exp[-2\tau(\chi)] (1 + z)^4}{2\chi^2}
P_{q_\perp}
\left(
k=\frac{\ell+1/2}{\chi},\chi
\right),
\label{eq:kszspec}
\end{equation}
where $\sigma_T$ is the Thomson cross section, $\bar{n}_{e0}$ is the mean electron number density today, and $T_0$ is the present-day CMB temperature. The optical depth to comoving distance $\chi$ is denoted by $\tau(\chi)$, while $P_{q_\perp}$ is the power spectrum of the transverse component of the electron momentum. We again employ the Limber approximation, $k\chi\approx\ell$.


\begin{figure}
\centering
\includegraphics[height=11cm,width=18cm]{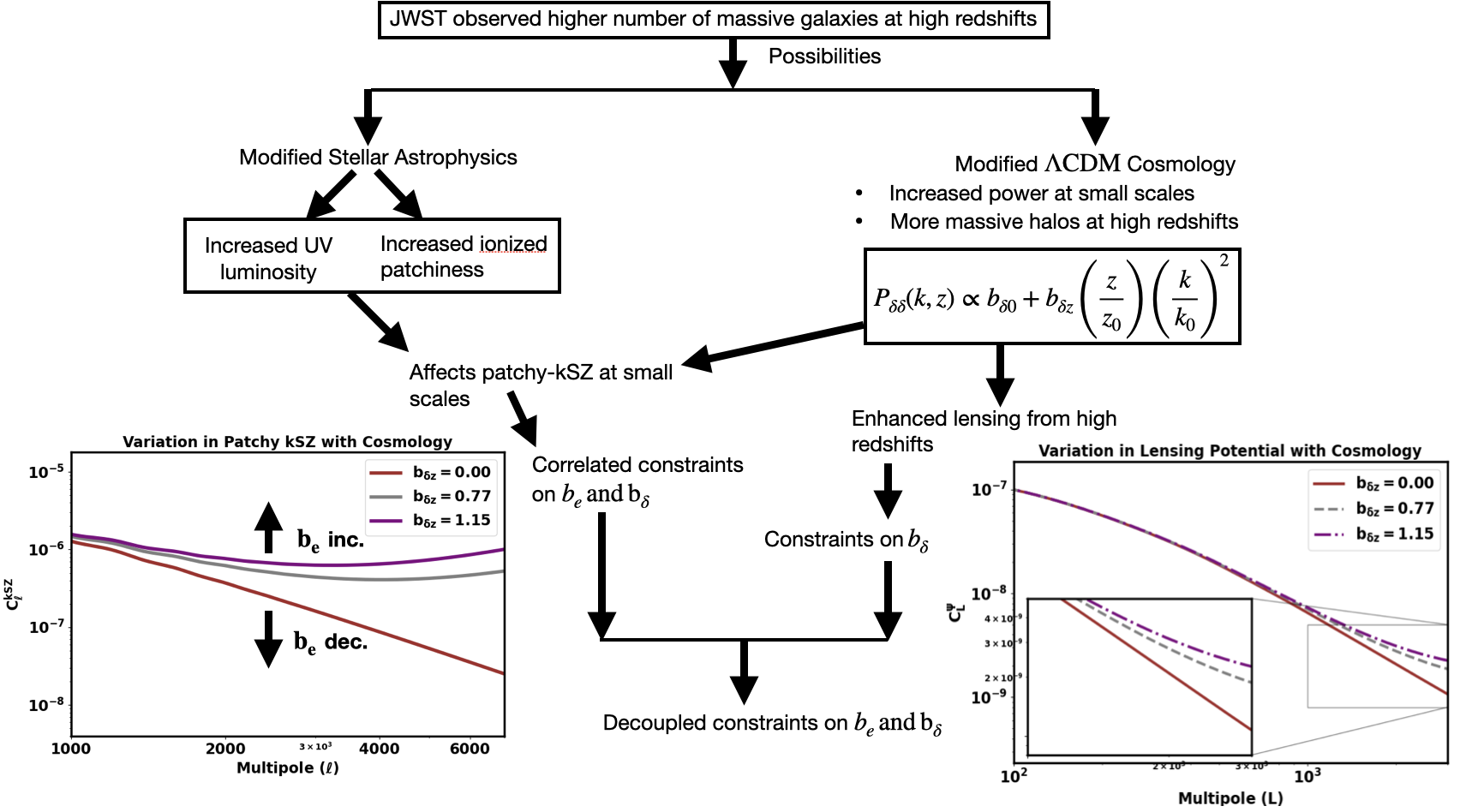}
\caption{The unexpectedly large population of massive JWST galaxies may arise from enhanced stellar and ionizing efficiencies or departures from $\Lambda$CDM that boost small-scale matter fluctuations and the abundance of massive halos. Although both scenarios can enhance the patchy-kSZ signal, their effects can be disentangled through a joint analysis of patchy-kSZ and CMB lensing. Since lensing directly probes the projected matter distribution, it independently constrains the matter-density bias $b_{\delta}$, allowing cosmological modifications to be distinguished from changes in reionization astrophysics, characterized by the electron-density bias $b_e$.}
\label{fig:flow}
\end{figure}

The two mechanisms considered above produce qualitatively different signatures in the CMB. The patchy-kSZ signal depends on both the underlying matter distribution and the astrophysical processes governing reionization. We describe these contributions through two effective parameters: $b_{\delta}$, which characterizes modifications to the matter fluctuations, and $b_e$, which captures changes in the ionized electron distribution. In contrast, CMB lensing probes the gravitational potentials generated by the total matter field and is therefore sensitive to $b_{\delta}$, without a direct dependence on reionization astrophysics. The parameter $b_e$ provides an effective description of the astrophysical contribution to the patchy-kSZ signal \citep{paul2021inevitable}. Its physical origin lies in the evolution of the ionization fraction $x_e$ during reionization. Changes in the ionizing efficiency of galaxies or their UV luminosity function $\Phi(M_{UV})$ modify the abundance and distribution of ionizing photons, thereby affecting the morphology of ionized regions.  
This distinction helps separate cosmological and astrophysical explanations for the JWST observations. If the excess of massive galaxies arises from enhanced stellar and ionizing efficiencies, the matter distribution can remain consistent with \(\Lambda\)CDM, while changes in the electron distribution enhance the patchy-kSZ signal through \(b_e\), leaving CMB lensing largely unchanged. Conversely, enhanced small-scale matter fluctuations increase the abundance of massive halos, modifying gravitational potentials and hence the lensing power spectrum, while also affecting patchy kSZ through changes in the matter, velocity, and ionization fields.

Since both mechanisms can enhance the patchy-kSZ signal, this observable alone cannot uniquely distinguish between them \citep{Mehta:2025xwf}. Combining it with CMB lensing helps break this degeneracy: enhancements in both observables favour modifications to the underlying matter distribution, whereas an enhanced kSZ signal with lensing consistent with \(\Lambda\)CDM points towards astrophysical modifications. Their complementary responses are illustrated schematically in Fig.~\ref{fig:flow}. Changes in the matter distribution also modify the lensing potential and consequently the observed CMB temperature and polarization spectra \citep{Lewis:2006fu}. For the small-scale modifications considered here, fluctuations at \(k>0.1\,{\rm Mpc}^{-1}\) and \(z>6\) contribute predominantly at \(\ell\gtrsim800\), enhancing both lensing and patchy-kSZ signals \citep{park2013kinetic,chen2023patchy,jain2024probing}. Thus, their joint analysis provides complementary information on the matter, velocity, and ionization fields, helping distinguish cosmological modifications from changes in early galaxy astrophysics. We now use ACT data to constrain these small-scale modifications through a joint analysis.
\section{Results}
\label{sec:results}

We use the ACT DR6 power spectra \citep{louis2025atacama,Qu:2024}, including auto- and cross-spectra of the 90, 150, and 220 GHz channels from PR5 and PR6, with their corresponding noise spectra. The joint CMB lensing--kSZ analysis includes $TT$, $TE$, and $EE$ spectra to exploit complementary temperature and polarization information. We exclude $B$-modes owing to limited ACT sensitivity and additional modelling and foreground challenges \citep{Lewis:2006fu}, although they may provide a complementary lensing probe in future SO analyses \citep{Mehta:2025xwf}.

We use CAMB \citep{2011ascl.soft02026L} to calculate lensed CMB spectra incorporating the modified lensing potential \citep{Okamoto:2003zw}. Foregrounds are modelled using ACT best-fit templates with fixed spectral shapes and free normalization amplitudes $A_{\rm fg}$, where $A_{\rm fg}=1$ corresponds to the best-fit spectra. We include post-reionization kSZ, Poisson and clustered CIB, thermal dust, radio sources, tSZ, and tSZ--CIB cross-power, marginalizing over their amplitudes using the priors in Table~\ref{tab:combined_priors}. Our theoretical predictions combine the lensed CMB, patchy-kSZ, and foreground contributions to test modifications to $\Lambda$CDM motivated by the enhanced abundance of high-redshift JWST galaxies. Although post-reionization and patchy-reionization kSZ are partially degenerate, they differ in redshift evolution and angular dependence: patchy kSZ traces ionized bubbles during reionization, whereas post-reionization kSZ originates predominantly from lower-redshift ionized structures and has a comparatively flatter spectral shape \citep{shaw2012deconstructing,Park:2011un}. Their contributions can therefore be distinguished using measurements over a broad multipole range \citep{choudhury2021cosmic,jain2024probing}.

\subsection{Explaining the high-redshift JWST observations from both cosmological and astrophysical modifications}
   \begin{figure}
    \centering
    \includegraphics[width=19cm, height=19cm]{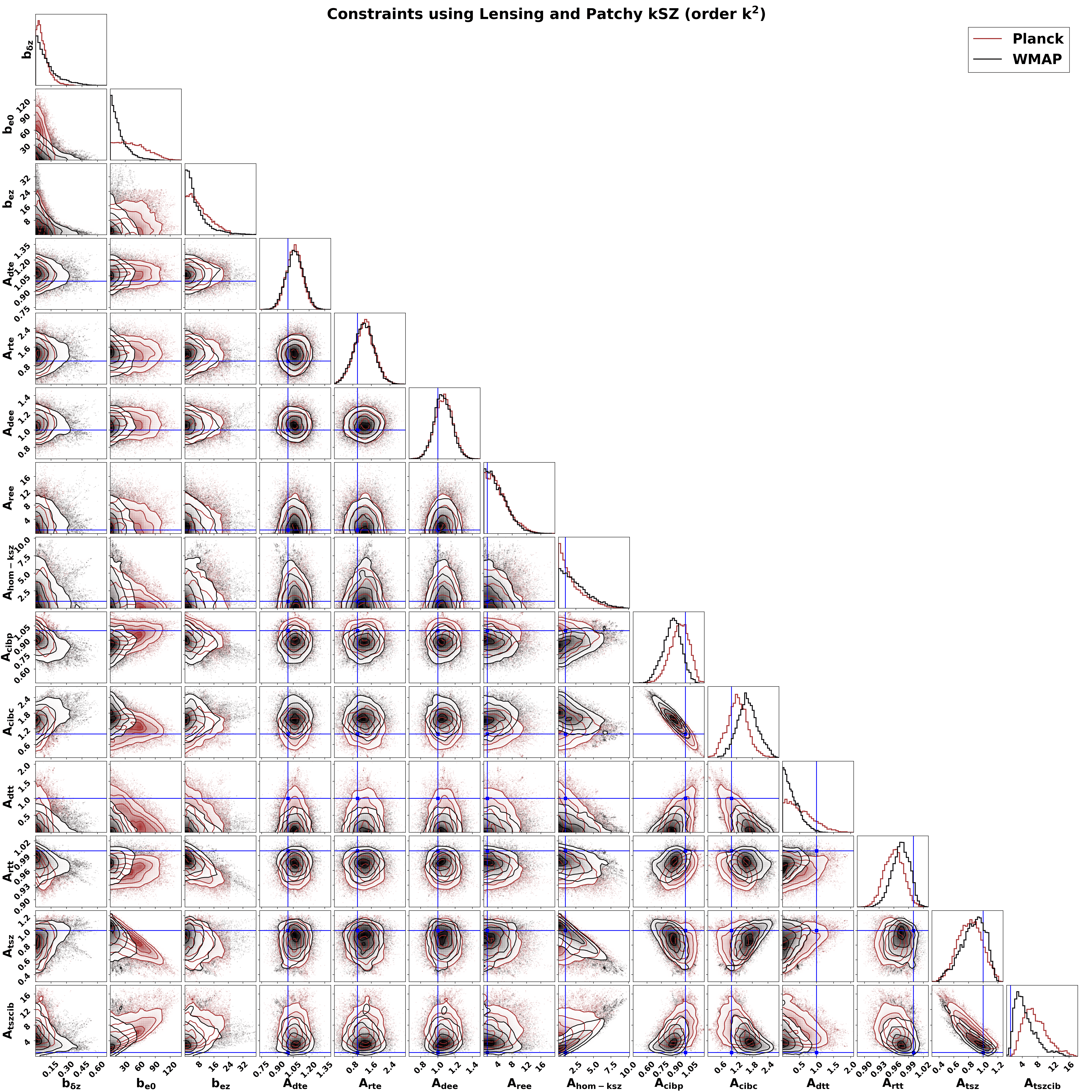}
    \caption{Constraints on cosmological modification and electron-density bias parameters from the joint CMB-lensing and patchy-kSZ analysis for the Planck and WMAP best-fit cosmological parameters. See the appendix \ref{sec:likelihood_priors} for more details on the likelihood analysis.}
    \label{fig:plwmap}
\end{figure}

We perform a Markov chain Monte Carlo (MCMC) analysis with \texttt{emcee} \citep{foreman2013emcee}  by jointly fitting the cosmological modification $b_{\delta z}$, electron-density bias parameters ($b_{e0}$ and $b_{e z}$), and foreground amplitudes ($A_{\rm fg}$'s) using a Gaussian likelihood combining the available auto- and cross-spectra at 90, 150, and 220 GHz (see Appendix~\ref{sec:likelihood_priors}). The theoretical spectrum is modelled as
\begin{align}
C_{\ell,XY}^{\nu_i\times\nu_j,\mathrm{th}}
={}&
C_{\ell,XY}^{\nu_i\times\nu_j,\mathrm{lens}}
(b_{\delta z})
+
\delta_{XT}\delta_{YT}\,
C_{\ell,TT}^{\nu_i\times\nu_j,\mathrm{patchy-kSZ}}
(b_{\delta z},b_{e0},b_{ez})
 +
\sum_{f\in \mathrm{fg}_{XY}}
A_f C_{\ell,XY,f}^{\nu_i\times\nu_j},
\label{eq:theory_frequency_spectra}
\end{align}
where $b_{\delta z}$ parametrizes modifications to the matter power spectrum, $b_{e0}$ and $b_{ez}$ describe the electron-density bias, and $A_f$ denotes the amplitude of foreground component $f$. The Kronecker-delta factors restrict the patchy-kSZ contribution to the $TT$ spectrum. The priors on these parameters are listed in Table~\ref{tab:combined_priors}. Also, the analysis is performed across the ACT bins with central values between from 2175 to 7525 (both bins included).

We use the Planck \citep{aghanim2020planck} and WMAP \citep{Bennett_2013} best-fit cosmologies to assess the sensitivity of our results to the assumed optical depth. In particular, $\tau_{\rm WMAP}=0.089$ is higher than $\tau_{\rm Planck}=0.054$, potentially indicating an earlier onset of reionization and a larger patchy-kSZ contribution. Higher optical depths are also of interest in the context of possible departures from $\Lambda$CDM suggested by DESI data \citep{Adame2024,Sailer2026OpticalDepth}, as well as alternative scenarios involving flash reionization and early structure formation.

Figure~\ref{fig:plwmap} shows the posterior constraints from the joint lensing--patchy-kSZ analysis. The 95\% confidence upper limits are
$b_{\delta z}<0.18$, $b_{e0}<95.06$, and $b_{ez}<19.87$ for Planck, and
$b_{\delta z}<0.34$, $b_{e0}<51.34$, and $b_{ez}<20.12$ for WMAP. These constraints are summarized in Table~\ref{tab:bias_upper_limits}.
The parameters $b_{\delta z}$ and the electron-density biases are partially degenerate because both affect the kSZ power. CMB lensing provides an independent probe of the matter distribution, helping to break this degeneracy. The differences between the Planck- and WMAP-based constraints also reflect the $A_s$--$\tau$ degeneracy, since the CMB temperature spectrum primarily constrains $A_s e^{-2\tau}$. The resulting differences in $A_s$ affect the predicted lensing and kSZ amplitudes and hence the inferred bias parameters. More precise measurements of $\tau$ from LiteBIRD \citep{Hazumi2021} will help determine whether a higher optical depth can reconcile DESI BAO and CMB constraints within $\Lambda$CDM or instead indicate departures from the standard model \citep{Adame2024,Sailer2026OpticalDepth}.

Flash reionization \citep{upadhyay2026tangledtau} and transient ionization during the Dark Ages \citep{weiner2026burstreionization} can produce distinct imprints on the optical depth and patchy-kSZ power. While $\tau$ probes the integrated free-electron density, kSZ is sensitive to the spatial distribution and velocities of free electrons. Its power therefore depends on the timing, duration, and structure of ionization; simulations generally find that it increases with the duration of reionization, although the scaling is model-dependent \citep{zhang2012ksz,battaglia2013reionization}. Combining kSZ and optical-depth measurements can thus distinguish ionization histories with similar integrated optical depths and constrain extreme early-ionization scenarios.

\begin{table}[htbp]
\centering
\caption{95\% confidence upper limits on the parameters from the Planck and WMAP best-fit cosmological parameters.}
\label{tab:bias_upper_limits}
\begin{tabular}{lcc}
\hline\hline
Parameter & Planck & WMAP \\
\hline
$b_{\delta z}$ & $<0.18$ & $<0.34$ \\
$b_{e0}$       & $<95.06$ & $<51.34$ \\
$b_{ez}$       & $<19.87$ & $<20.12$ \\
\hline\hline
\end{tabular}
\end{table}

\begin{figure}
\centering
\includegraphics[height=7cm,width=10cm]{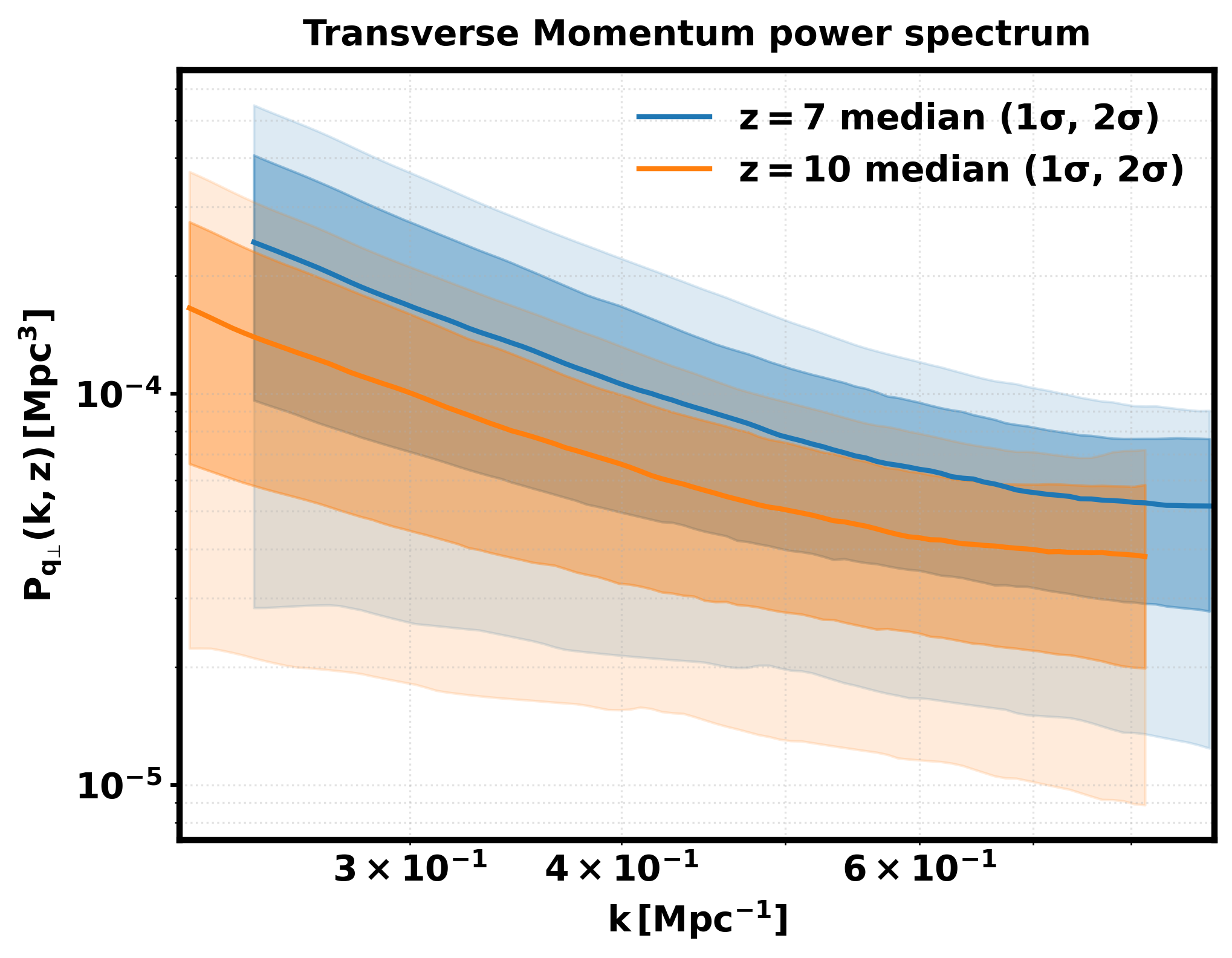}
\caption{Constraints on the transverse momentum power spectrum from the joint CMB-lensing and patchy-kSZ analysis at $z=7$ and $z=10$. The solid lines show the median power spectra with the $68\%$ and $95\%$ C.I shown in thicker and lighter shades respectively.}
\label{fig:mompow}
\end{figure}

The inferred constraints can also be used to reconstruct the small-scale matter and transverse momentum power spectra at high redshifts. Figures~\ref{fig:matpow} and~\ref{fig:mompow} show the constraints on $P(k)$ and $P_{q_{\perp}}(k)$, respectively, at $z=7$ and 10. The $1\sigma$ and $2\sigma$ regions are shown, with the fiducial $\Lambda$CDM matter power spectra indicated by dashed lines in Fig.~\ref{fig:matpow} and the median momentum power spectra by solid lines in Fig.~\ref{fig:mompow}. While $P(k)$ probes the density fluctuations governing halo formation and early galaxy abundance, $P_{q_{\perp}}(k)$ traces the transverse electron momentum field sourcing the kSZ signal. Their joint reconstruction therefore connects the matter distribution to the baryonic content at high redshifts. The accessible wavenumber range is determined by mapping the ACT multipole range to physical scales using the Limber approximation, $k\chi\simeq\ell$. Future higher-resolution CMB surveys will probe smaller scales and improve these constraints.

{In our earlier work, we showed that unexpectedly luminous high-redshift JWST galaxies could be explained by enhancing the small-scale matter power spectrum through a modification parameterized by \(b_{\delta z}\) \citep{Mehta:2025xwf}. The best-fit scenario required \(b_{\delta z}=1.15\), with the enhancement increasing towards smaller scales and higher redshifts. Such a modification also enhances the CMB lensing potential, leaving an observable imprint on the lensed temperature and polarization spectra. Using current data, we obtain 95\% upper limits of \(b_{\delta z}<0.18\) for Planck and \(b_{\delta z}<0.34\) for WMAP, both substantially below the value required by the JWST-motivated scenario. Thus, the required enhancement in the matter power spectrum is incompatible with the observed CMB spectra, disfavoring this modified-cosmology explanation while leaving modified galaxy astrophysics as a viable alternative. These constraints may, however, be affected by foreground contamination, which future CMB observations can help mitigate.

Our earlier forecasts \citep{Mehta:2025xwf}, based on reconstructed CMB lensing and patchy-kSZ signals for the Simons Observatory (SO) and CMB-S4, yielded \(b_{\delta z}<0.26\) and \(b_{\delta z}<0.14\), respectively, at 95\% credibility, assuming fiducial \(\Lambda\)CDM and complex foreground models. Marginalizing over foreground components and their degeneracies with cosmological signals increases the covariance of the reconstructed observables, reducing the constraining power while retaining sensitivity to modified power-spectrum scenarios. The present work instead provides data-driven constraints by fitting observed CMB temperature and polarization spectra using foreground models similar to those adopted by the ACT collaboration, but with broader amplitude priors \citep{louis2025atacama}. Future experiments such as SO can significantly improve these constraints, provided that complex foregrounds and their covariance with cosmological signals are accurately modelled.} 

Finally, the inferred patchy-kSZ amplitude is subject to degeneracies with other foregrounds, particularly tSZ--CIB cross-power and the clustered and Poisson contributions from dusty galaxies. Their frequency and multipole dependence help distinguish these components, but the limited number of ACT frequency channels allows some redistribution of power between foregrounds and patchy kSZ. Consequently, the inferred kSZ amplitude depends on the foreground templates and their priors. In future, SO will improve these measurements with more frequency channels and better instrument sensitivity.

\section{Discussion and Conclusion}
\label{sec:conclude}

The enhanced abundance of high-redshift galaxies reported by JWST raises the question of whether these observations require modifications to the standard cosmological model or can be explained by changes in galaxy formation and evolution. An increased population of early galaxies could enhance the ionizing-photon budget and alter the timing and morphology of reionization, thereby affecting the patchy kinetic Sunyaev--Zel'dovich (kSZ) signal. However, this connection depends on the ionizing efficiency, escape fraction, source clustering, and reionization history. We investigate these possibilities through a joint analysis of small-scale CMB lensing and patchy-kSZ measurements from ACT DR6 \citep{louis2025atacama,Qu:2024}.

CMB weak lensing probes the projected matter distribution, while patchy kSZ traces fluctuations in the free-electron momentum field during reionization. Their complementary responses constrain modifications to the matter power spectrum and the effective electron-density bias. We obtain 95\% credible upper limits of \(b_{\delta z}<0.18\) and \(b_{\delta z}<0.34\) for the Planck- and WMAP-based cosmological parameters, respectively. The corresponding limits on the electron-density bias parameters are \(b_{e0}<95.06\) and \(b_{ez}<19.87\) for Planck, and \(b_{e0}<51.34\) and \(b_{ez}<20.12\) for WMAP (Table~\ref{tab:bias_upper_limits}). These parameters characterize the effective electron-density contribution over the observed multipole range rather than the full redshift-dependent electron-density bias. Notably, both analyses constrain \(b_{\delta z}\) well below the value of 1.15 required by the modified-cosmology scenario proposed in our earlier work to explain the unexpectedly luminous high-redshift JWST galaxies through enhanced small-scale matter power \citep{Mehta:2025xwf}. This disfavors modified cosmology as the sole explanation for the JWST observations (Fig.~\ref{fig:matpow}), pointing instead towards modifications in early galaxy formation and astrophysics. The differences between the Planck- and WMAP-based constraints also highlight their sensitivity to the adopted optical depth and other cosmological parameters. Nevertheless, modified galaxy astrophysics remains a viable alternative, and these constraints can further test scenarios involving unusually early and efficient structure formation.

Our analysis also enables reconstruction of the small-scale transverse electron-momentum power spectrum, \(P_{q_{\perp}}(k)\), at \(z=7\) and \(z=10\) (Fig.~\ref{fig:mompow}). Together, the matter and electron-momentum power spectra probe the fluctuations governing halo formation and the baryonic processes responsible for the kSZ signal, providing complementary tests of enhanced small-scale structure. The accessible wavenumber ranges are determined by mapping the ACT multipole range using the Limber approximation, \(k\chi\simeq\ell\), and can be extended with SO.

Due to the limited sensitivity and fewer frequency channels of the current data and theoretical modeling uncertainties, there are a few limitations of the current analysis, which we list here and can be improved in the future: (i) Contamination from galactic and extragalactic foregrounds can be a potential source of contamination at small-scales CMB anisotropies. This can be improved further with future observations and considering more complicated foreground models \citep{Mehta:2025xwf}; (ii) The impact of baryonic processes, particularly feedback, can suppress matter clustering and CMB lensing power at high multipoles, potentially affecting scales of $k\gtrsim1\,\mathrm{Mpc}^{-1}$ \citep{mccarthy2022baryonic,upadhye2024non}. X-ray and thermal-SZ observations of galaxy clusters, together with cross-correlations of CMB lensing and galaxy surveys, can provide complementary information on baryonic physics and the redshift dependence of the matter distribution. Furthermore, the connection between galaxy abundance and patchy-kSZ power is not one-to-one: additional galaxies enhance reionization only if they contribute sufficiently to the escaped ionizing emissivity, while the resulting signal depends on the duration and spatial morphology of reionization. Consequently, a tension with the allowed patchy-kSZ power would constrain the corresponding galaxy-formation and reionization scenarios rather than the observed galaxy abundance alone. (iii) The interpretation of the patchy-kSZ signal is also subject to degeneracies with post-reionization kSZ, dusty-galaxy emission, and the tSZ--CIB cross-correlation. Imperfect modelling can redistribute power among these components, making the inferred constraints conditional on the adopted templates and amplitude priors \citep{Park:2011un,shaw2012deconstructing,choudhury2021cosmic,jain2024probing}. More realistic models of early star formation, feedback, and dust attenuation are therefore essential for assessing whether the JWST observations can be accommodated within $\Lambda$CDM \citep{zavala2023dusty,lovell2023extreme}. {We will also explore which halos contribute to reionization, within $\Lambda$CDM, as per ACT data in an ongoing work \citep{Mehta:2026:new_script}. The early Pop-III stars will act as remnants for black-hole binaries and can be studied using gravitational waves, which will be considered in an ongoing work \citep{Mehta:2026:new_pop3}.}
If these astrophysical ingredients prove insufficient, observations may motivate extensions to the standard cosmological model that modify small-scale structure formation \citep{Tulin:2017ara,Bullock:2017xww}. 

Future CMB observations will improve these tests through increased sensitivity and complementary lensing measurements. In particular, the Simons Observatory (SO) \citep{Ade_2019} will provide an additional lensing reconstruction using its $EB$ estimator, which exploits the coupling between E- and lensing-induced B-mode polarization with more complicated galactic foregrounds \citep{Mehta:2025xwf}, while LiteBIRD will improve constraints on large-scale CMB polarization and optical depth \citep{Hazumi2021}. kSZ tomography provides another means of separating patchy and post-reionization kSZ contributions by cross-correlating small-scale CMB temperature fluctuations with large-scale-structure tracers in redshift bins. Forecasts indicate that combining CMB-S4 with the Dark Energy Spectroscopic Instrument (DESI)  could detect the post-reionization kSZ component with a signal-to-noise ratio of approximately 500 \citep{Smith:2018bpn}.

 {In summary, we present the first joint analysis of CMB weak lensing and patchy kSZ to provide a stringent limit on the small-scale matter power spectrum in the high-redshift Universe. Most importantly, the constraints on \(b_{\delta z}\) are substantially stronger, ruling out the scenario of a modified cosmological matter power spectrum as the sole reason to explain the enhanced abundance of luminous high-redshift galaxies observed by JWST. Consequently, the unexpectedly luminous high-redshift galaxy population is more plausibly attributed to modifications in early galaxy formation and astrophysical processes within the standard \(\Lambda\)CDM framework. Our results thus highlight the power of combining CMB weak lensing and patchy kSZ as independent probes of early structure formation and demonstrate how CMB observations can distinguish between modifications to the underlying cosmology and changes in galaxy astrophysics, and in future their application to upcoming CMB experiments will bring deeper insights into the high-redshift Universe.}
\section*{ACKNOWLEDGEMENT}
    This work is a part of the $\langle \texttt{data|theory}\rangle$ \texttt{Universe-Lab}, supported by the TIFR  and the Department of Atomic Energy, Government of India, under
Project Identification No. RTI 4012. The authors express their gratitude to the $\langle \texttt{data|theory}\rangle$ \texttt{Universe-Lab} and the TIFR CCHPC facility for meeting the computational needs. We would also like to thank Tirthankar Roy Choudhury and Divesh Jain for useful discussion and insights on the work. 
 Also, the following packages were used for this work: Astropy \citep{astropy:2022},
, NumPy \citep{harris2020array}
CAMB \citep{2011ascl.soft02026L}, SciPy \citep{2020SciPy-NMeth}, Matplotlib \citep{Hunter:2007}, emcee \citep{foreman2013emcee}.

\bibliographystyle{aasjournalv7}

\bibliography{references}{}

\appendix

\section{Likelihood and Priors}
\label{sec:likelihood_priors}

We use the ACT DR6 power spectra \citep{louis2025atacama}, including the auto- and cross-spectra of the 90, 150, and 220 GHz frequency channels from PR5 and PR6, along with their corresponding noise spectra. The joint CMB lensing--kSZ analysis includes the $TT$, $TE$, and $EE$ spectra to exploit complementary information from temperature and polarization anisotropies. We exclude B-mode polarization owing to the limited sensitivity of current ACT data and additional modelling and foreground challenges \citep{Lewis:2006fu}. These modes may provide a complementary probe of the lensing potential in future SO analyses \citep{Mehta:2025xwf}.

We use CAMB \citep{2011ascl.soft02026L} to calculate the lensed CMB spectra incorporating the modified lensing potential. The theoretical predictions also include patchy and post-reionization kSZ signals and foreground contributions modelled using ACT best-fit templates. We fix the foreground spectral shapes and vary their amplitudes through normalization parameters $A_{\rm fg}$, with $A_{\rm fg}=1$ corresponding to the ACT best-fit spectra. The included foregrounds are post-reionization kSZ, Poisson and clustered CIB, thermal dust, radio sources, tSZ, and tSZ--CIB cross-power.

\begin{table*}[htbp]
    \centering
    \caption{Uniform priors on cosmological modification, electron-density bias, and foreground amplitude parameters for the ACT analysis.}
    \label{tab:combined_priors}
    \begin{tabular}{lcc}
        \hline\hline
        Parameter / component & Spectrum & Prior \\
        \hline
        $b_{\delta z}$ (Cosmological modification) & -- & $[0,10]$ \\
        $b_{e0}$ (Scale-independent electron-density bias) & -- & $[0,150]$ \\
        $b_{ez}$ (Scale-dependent electron-density bias) & -- & $[0,40]$ \\
        \hline
        $A_{\rm dte}$, $A_{\rm rte}$ (Dust and radio sources) & $TE$ & $[0,20]$ \\
        $A_{\rm dee}$, $A_{\rm ree}$ (Dust and radio sources) & $EE$ & $[0,20]$ \\
        $A_{\rm hom-kSZ}$, $A_{\rm cibp}$, $A_{\rm cibc}$,
        $A_{\rm dtt}$, $A_{\rm tsz}$, $A_{\rm tszcib}$
        (Post-reionization kSZ, CIB-P, CIB-C, dust, tSZ, tSZ-CIB)
        & $TT$ & $[0,20]$ \\
        \hline\hline
    \end{tabular}
\end{table*}

We jointly constrain the cosmological modification parameter $b_{\delta z}$, the electron-density bias parameters $b_{e0}$ and $b_{ez}$, and the foreground amplitudes. The former parameter captures modifications to the cosmological evolution, while $b_{e0}$ and $b_{ez}$ characterize the scale-independent and scale-dependent electron-density biases, respectively. The foreground amplitudes are marginalized over simultaneously with these parameters. We adopt uniform priors over the ranges listed in Table~\ref{tab:combined_priors}. The foreground priors are chosen to be broader than those commonly used in Planck analyses, accounting for differences in frequency coverage, angular resolution, multipole range, and foreground modelling between the experiments. Consequently, the inferred lensing and patchy-kSZ constraints are conditional on the adopted foreground templates and prior ranges, with possible foreground mis-modelling contributing to systematic uncertainties.

We adopt a Gaussian likelihood and combine the available likelihood contributions from the auto- and cross-frequency spectra for $TT$, $TE$, and $EE$. The likelihood is written as
\begin{align}
-2\ln\mathcal{L}(\boldsymbol{\theta})
=
\sum_{XY\in\{TT,TE,EE\}}
\sum_{\nu_i\leq\nu_j}
\sum_{\ell}
\frac{
\left[
\widehat{C}_{\ell,XY}^{\nu_i\times\nu_j}
-
C_{\ell,XY}^{\nu_i\times\nu_j,\mathrm{th}}
(\boldsymbol{\theta})
\right]^2
}{
\sigma_{\ell,XY,\nu_i\times\nu_j}^{2}
},
\label{eq:gaussian_likelihood}
\end{align}
where $\boldsymbol{\theta}$ denotes the cosmological, electron-density bias, and foreground parameters. Here, $\widehat{C}_{\ell,XY}^{\nu_i\times\nu_j}$ and $C_{\ell,XY}^{\nu_i\times\nu_j,\mathrm{th}}$ denote the observed and theoretical angular power spectra, respectively, and $\sigma_{\ell,XY,\nu_i\times\nu_j}$ is the corresponding uncertainty. The sum over $XY$ includes the $TT$, $TE$, and $EE$ spectra, while $\nu_i$ and $\nu_j$ denote the frequency channels, with $\nu_i\leq\nu_j$ ensuring that each frequency pair is counted only once. We use the ACT multipole range $2175<\ell<7525$, corresponding to the available binned multipoles. The uncertainties are obtained from the ACT DR6 covariance, including instrumental noise.

\end{document}